\documentclass[journal,a4paper]{IEEEtran}

\usepackage[T1]{fontenc}
\usepackage{amsmath,amssymb}
\usepackage{graphicx}
\usepackage{array,booktabs,calc,multirow}
\usepackage{cite}
\usepackage[hidelinks]{hyperref}

\begin{document}

\title{SAAM: Spintronic Adaptive Approximate Memory}
\author{Abdolah Amirany, \IEEEmembership{Senior Member, IEEE}, HamidReza Imani, Samuel Farid, and Tarek El-Ghazawi, \IEEEmembership{Fellow, IEEE}%
\thanks{Abdolah Amirany, HamidReza Imani, Samuel Farid, and Tarek El-Ghazawi are with the Department of Electrical and Computer Engineering, The George Washington University, Washington, DC, 20052, USA (a.amirany@gwu.edu, hamidreza@gwu.edu, sfarid@gwu.edu, tarek@gwu.edu).}}
\maketitle

\begin{abstract}
This paper proposes a novel spintronic adaptive approximate memory (SAAM) for hardware implementation of neural network. Benefiting from the stochastic behavior of magnetic tunnel junctions (MTJ) we propose a methodology adaptive approximation. SAAM offers an innovative solution for storing neural network weights with input data-dependent controlled accuracy. The proposed memory significantly reduces power consumption and area overhead while minimizing the loss of accuracy. Key features include bitwise control over memory accuracy, an approximation-aware learning algorithm, and an adaptive write circuit which broadens applications of the designed approximate memory, beyond neural network hardware accelerators. The paper evaluates SAAM\textquotesingle s performance through functional simulations, statistical analyses, and neural network implementations, demonstrating its advantages over existing approximate memories. These simulations demonstrate power efficiency improvements ranging from 10\% to 40\%. It was shown that this enhancement is achieved at the cost of a negligible accuracy reduction, ranging from 1\% to 7\%.
\end{abstract}


\section{Introduction}\label{introduction}

\IEEEPARstart{N}{eural} networks (NN), which constitute the backbone of many artificial intelligence (AI) applications, heavily rely on the storage and precision of their weight parameters \cite{ref1,ref2}. The weight number problem of AI emerges with increasing attention towards hardware implementation of AI \cite{ref3,ref4}. In many AI hardware accelerators with limited resources, such as embedded systems and edge devices, the challenge of representing an storing these weights becomes more and more important \cite{ref5}.

There are different ways to address the weight number issue and the associated challenges. These solutions include, but are not limited to, quantized NN (QNN) \cite{ref4} and approximate NN (ANN) \cite{ref6}. Approximation can be introduced at different stages of an NN, one of which is the weights memory. Approximate memory can be employed for storing NN weights, with the goal of reducing area and power consumption. Quantization is also a very effective method to reduce the number of bits required for weight storage. At the same time quantization also reduce power consumption and area overhead \cite{ref3,ref7}. Despite this advantage quantization may suffer from high network accuracy drop which limit its application in accuracy sensitive applications.

The approximate memories don't offer the fascinating power and area efficiency of QNNs, but they don't suffer from high accuracy drop of QNNs. There are many ways for hardware implementation of approximate memories. In CMOS world the two widely used of these ways are: low supply voltage static random access memory (SRAM) \cite{ref8} and low refresh rate dynamic random access memory (DRAM) \cite{ref9}. Considering that these two methods only control the frequency of DRAM and supply voltage of SRAM, these methods do not reduce the area, but they do reduce the power consumption. Another major drawback of the two mentioned methods is that these two methods affect the entire memory because it is not possible to control the supply voltage or the frequency of a part of the memory separately or it is very difficult. This issue results in a trade-off: to achieve significant power reduction using these methods, we must substantially reduce the supply voltage or frequency, leading to a notable drop in NN accuracy. Conversely, maintaining accuracy results in only a marginal reduction in power consumption.

One of the technologies that can address the aforementioned issues and also bring some other fascinating advantage is spintronic. These advantages are compatibility with CMOS transistors, high endurance, and most importantly nonvolatility \cite{ref10}. Thanks to these advantages spintronics can have promising applications in data storage, sensors, and computing. It has the potential to create more energy-efficient and faster electronic devices while also enabling new paradigms in computing and information processing \cite{ref11}. Magnetic tunnel junction (MTJ) as the basic of the spintronic circuit also have a very special property that can be useful in approximate computing and approximate memory implementation \cite{ref12}. This feature is the stochastic behavior of MTJ in the current below the critical current \cite{ref13}.

Using the stochastic behavior of the MTJ in the current below the critical current a new kind of the approximate memory proposed in this paper that can be used in hardware implementation of NN. Due to the fact that in the proposed memory, the accuracy control factor is the MTJ switching current, and this factor can easily be controlled by the size of the transistors, the proposed method can apply different approximations to the bits with different values. This feature has caused the proposed method to reduce the power consumption without significant loss of accuracy. Also, the proposed method reduces area which was not possible in low supply voltage SRAM and low refresh rate DRAM. Also, to further investigate the effectiveness of the proposed method, this method was applied both on the network with signed and unsigned weights using an 8-bits memory structure. Also, to improve the accuracy drop in this paper, two other methods are also proposed. In the approximation-aware learning, the effect of approximation is introduced in the learning algorithm, which significantly improves the accuracy without imposing any hardware overhead. Also, a control circuit has been added to the proposed memory, which determines the accuracy based on the input values. This adaptive method makes it possible to use the proposed memory in other applications such as image processing in addition to the hardware implementation of neural networks.

\begin{figure}[!t]
\centering
\begin{tabular}{@{}c@{\hspace{1em}}c@{}}
\includegraphics[height=0.86in]{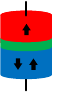} &
\includegraphics[height=0.86in]{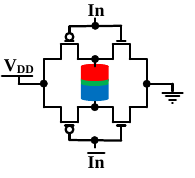} \\
(a) & (b)
\end{tabular}
\caption{MTJ Structure \cite{ref13} (a) conceptual structure (b) MTJ write circuit}
\label{fig:mtj-structure}
\end{figure}

\begin{figure}[!t]
\centering
\includegraphics[width=\columnwidth]{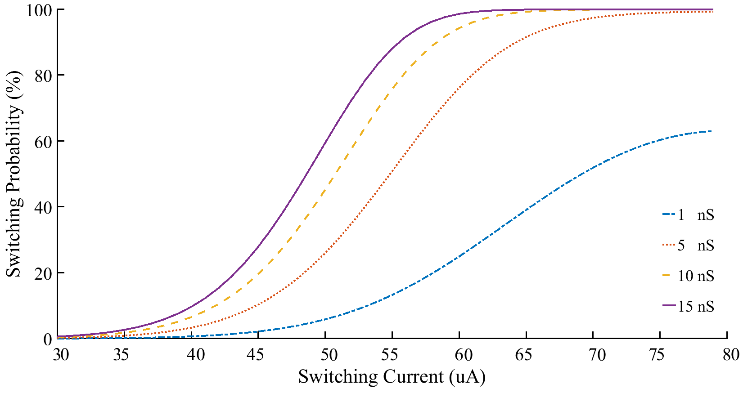}

\caption{MTJ switching probability for different current pulse durations \cite{ref13}}
\label{fig:mtj-switching-probability}
\end{figure}

The rest of the paper is organized as follows: Section~\ref{background} review the spintronic technology, stochastic behavior of the MTJ and previous CMOS and spintronic approximate memories. The proposed spintronic approximate memory explained in Section~\ref{proposed-spintronic-approximate-memory}. In Section~\ref{results-and-discusions}, first the functionality of the proposed circuit investigated and then the performance of the proposed circuit in implementation of different neural network assessed. Also, the effect of process variation on the performance and accuracy of the proposed memory cell was investigated in Section~\ref{results-and-discusions}. Finally, Section~\ref{conclusion} concludes the paper.

\section{Background}\label{background}

\subsection{MTJ and Its Stochastic Behaviour}\label{mtj-and-its-stochastic-behaivour}

MTJ is the fundamental component of spintronic circuit. MTJ is a sandwich-like structure device with two ferromagnetic layers separated by a thin insulating barrier as shown in Fig.~\ref{fig:mtj-structure} \cite{ref13}. MTJ operates based on quantum phenomena called tunneling magnetoresistance (TMR). Based on this phenomena, resistance of the junction varies based on the relative alignment of the magnetic moments in the ferromagnetic layers \cite{ref13}. When these moments are parallel (P), electrons can easily tunnel through, resulting in a low-resistance state. Conversely, when the moments are antiparallel (AP), tunneling becomes less likely, leading to a high-resistance state. This property is used in various applications, including magnetoresistive sensors for detecting magnetic fields and magnetoresistive RAM (MRAM). MTJ as nonvolatile memory technology also known for its speed, low power consumption, and high endurance \cite{ref13}.

On of the key parameter in the MTJ device is critical current. The critical current in an MTJ is the minimum electrical current density necessary to induce a deterministic and controlled switching of the magnetic orientation of one of its ferromagnetic layers \cite{ref13}. This parameter plays a vital role in the operation of the MTJ, particularly in applications like MRAM, where low-power, fast, and reliable switching of data bits is essential. Equation~\eqref{eq:switching-probability} shows the switching probability of the MTJ in current below the critical currents \cite{ref13}.

\begin{equation}
\label{eq:switching-probability}
P(I,t) = 1 - \exp\left\{-\frac{t}{T_0}\exp\left[-\Delta
           \left(1-\frac{I}{I_{\mathrm{cri}}}\right)^2\right]\right\}.
\end{equation}

In Equation~\eqref{eq:switching-probability}, \emph{t} is the width of the applied current pulse, \(T_0\) is the attempt time, \emph{\(\Delta\)} is the thermal stability factor, \emph{I} is the current magnitude pass through MTJ, and \emph{I\textsubscript{cri}} is the critical current, \cite{ref14}. Fig.~\ref{fig:mtj-switching-probability} shows the MTJ switching probability for different current pulse durations.

This feature have many application such as true random number generation \cite{ref15,ref16} and stochastic computing \cite{ref5,ref17}. This feature can be employed in the design of approximate memory. We can reduce the MTJ switching current below the critical current, resulting in a small percentage error in data storage accuracy while saving a significant amount of power.

\subsection{CMOS Approximate Memory Implementation}\label{cmos-approximate-memory-implementation}

In CMOS world there are two kinds of approximate memory, low supply voltage SRAM \cite{ref8} and low refresh rate DRAM \cite{ref9}. In conventional SRAM, the cells are designed to operate at a specific supply voltage level, which ensures stable and accurate read and write operations. However, in low supply voltage SRAM, the supply voltage is intentionally reduced to a level below the nominal voltage. This lower voltage reduces the energy consumed by each memory cell during operations. This voltage reduction can introduce three different kinds of errors: read error, write error and bit flipping.

Supply voltage reduction offers fascinating energy savings since power consumption is quadratically related to supply voltage. However, this method has two drawbacks \cite{ref8}. First, the precise control of the supply voltage for different parts of the circuit is challenging and can lead to wiring and routing complexity. Second, in this method, we lack bit-level control over the supply voltage of memory and can only reduce the entire memory cell\textquotesingle s supply voltage, which can introduce errors in the most significant bits (MSB). Errors in MSBs result in a significant loss of accuracy in neural networks.

In typical DRAM, a refresh operation occurs at a high rate to prevent data loss due to charge leakage. This refresh operation consumes a non-negligible amount of power \cite{ref9}. Low refresh rate DRAM, as its name suggests, reduces the frequency of these refresh operations. This reduction in the refresh rate results in lower power consumption compared to traditional DRAM but can cause data loss \cite{ref9}.

Both low supply voltage SRAM and the low refresh rate DRAM methods lack bit-level control. Regarding low refresh rate DRAM, it can be said that this method is more practical from a fabrication and implementation point of view. The low refresh rate DRAM also doesn\textquotesingle t impose wiring and routing complexity, but this method is less power-efficient because power is quadratically related to supply voltage, while it is linearly related to frequency.

Also, low refresh rate DRAM method is strongly influenced by fabrication process variation and environmental conditions. These two factors exponentially change the leakage current of the transistors, which are the cause of data loss in DRAM, and as a result, the low refresh rate DRAM error rate is different in different environmental conditions and for even different chips.

\begin{figure}[!t]
\centering
\includegraphics[width=\columnwidth]{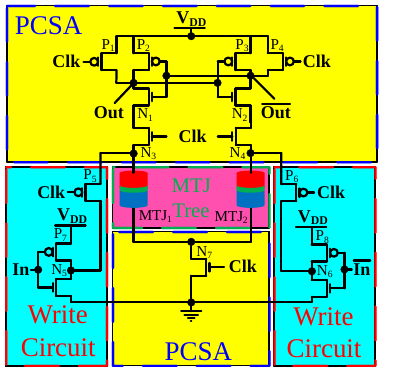}
\caption{Proposed spintronic approximate memory circuit}
\label{fig:approximate-memory-circuit}
\end{figure}

\subsection{Previous Spintronic Approximate Memories}\label{previous-spintronic-approximate-memories}

An spintronic approximate memory proposed in \cite{ref18} that offers significant advantages, especially in its integration for approximate computing. The proposed design in \cite{ref18} utilizes the inherent strengths of spintronic technology, like nonvolatility and high density, to enhance energy efficiency and performance in application such as image processing. The proposed design in \cite{ref18} is particularly advantageous in applications where slight inaccuracies are permissible, thereby reducing write latency and energy consumption.

Despite the aforementioned benefits, the proposed design in \cite{ref18} faces challenges, mainly in balancing error rates with overall system gains and addressing fabrication process variations. These challenges are essential considerations for ensuring the practicality and reliability of approximate memories in real-world applications. Also fixed level of approximation in the proposed design in \cite{ref18} impacts its circuit performance and reliability. This fixed approximation approach can lead to challenges in maintaining consistent performance across different applications, potentially affecting the overall effectiveness of the proposed design in \cite{ref18} in certain computing applications.

The authors of \cite{ref19} try to enhance the energy efficiency of spintronic memories through approximate storage. They identify mechanisms at the bit-level for energy-quality trade-offs and propose a quality-configurable memory array design, which allows data storage with varying accuracy based on application requirements.

As the proposed design in \cite{ref19} pushes for lower energy consumption, it may lead to increased error rates, affecting the reliability of stored data. Additionally, fabrication process variation can significantly impact the performance and consistency of the proposed design in \cite{ref19}. Also the quality-configurable method proposed in \cite{ref19} require sophisticated control mechanisms to adjust the level of approximation, which will lead to a significant area overhead.

\subsection{Quantized Neural Networks}\label{quantized-neural-networks}

QNNs are a type of neural network in which the weights and/or activations of the network are quantized to a lower bit-width representation, typically using fewer bits than the standard 32-bit or 64-bit floating-point format \cite{ref4}. This quantization process reduces the computational and memory requirements of the neural network, making it more power-efficient and suitable for deployment on resource-constrained devices. However, QNNs also come with some drawbacks. Most importance of these drawbacks is loss of model accuracy, training challenges, and sensitivity to weight initialization.

One of the primary drawbacks of quantization is that reducing the bit-width of weights and activations can lead to a loss of model accuracy \cite{ref4}. More aggressive quantization, such as reducing weights to very low bit-widths like binary and ternary, can result in significant degradation in performance \cite{ref20}.

QNNs also often require specialized training techniques. Training models with lower bit-width representations can be less stable and may require additional techniques like quantization-aware training to achieve reasonable accuracy \cite{ref7}. At the same time QNNs can be sensitive to weight initialization, making it crucial to find suitable initialization schemes to achieve good convergence during training \cite{ref20}.

\section{Proposed Spintronic Approximate Memory}\label{proposed-spintronic-approximate-memory}

In this section we first explain the details and operation principal of the proposed spintronic approximate memory cell. After that the approximation-aware training method is also explained. To generalize the application of the proposed spintronic approximate memory an adaptive write circuit also designed in this section. Finaly using the designed spintronic approximate memory cells we propose an 8-bits memory array.

\subsection{ Approximate Memory Cell}\label{approximate-memory-cell}

Fig.~\ref{fig:approximate-memory-circuit} shows the circuit schematic of the proposed spintronic approximate memory. As this figure shows the proposed memory circuit comprise of three parts: precharge sense amplifier (PCSA), MTJ tree and write circuit. The proposed memory circuit is very similar to conventional PCSA-based spintronic memory \cite{ref21} except that we reduce the size of the write circuit transistors (P\textsubscript{5}-P\textsubscript{8}, and N\textsubscript{5}-N\textsubscript{6}) by 40\% to reduce the MTJ switching current below the critical current. As a result, the probability of MTJ switching is reduced by 10\%. In practical terms, this means that the stored data is correct 90\% of the time.

At first glance, a 40\% reduction in the size of the 6 transistors might not seem to offer a significant area reduction. However, it\textquotesingle s crucial to note that write circuit transistors are typically quite large, often five times of the size of minimum-size transistors \cite{ref2}. Considering this, reducing the size of these transistors by 40\% is roughly equivalent to removing 12 minimum-size transistors from the circuit. It\textquotesingle s worth remembering that, excluding the write circuit, a spintronic memory circuit consists of only 9 minimum-size transistors.

Like conventional PCSA-based memory, the operation of the proposed memory can be divided into two following phases:

\subsubsection{Precharge Phase}
Dring this time the Clk is at its low level hence the PMOSs P\textsubscript{1} and P\textsubscript{4} turn on and precharge Out and \(\overline{Out}\) to V\textsubscript{DD}. At the same time P\textsubscript{5} and P\textsubscript{6} turn on and connect MTJ\textsubscript{1} and MTJ\textsubscript{2} to the write circuit for write operation.

\subsubsection{Evaluation Phase}
Dring the evalution phase also know as read plase, Clk become high and discconet write cricuit from the MTJs. At the same time N\textsubscript{3} and N\textsubscript{4} turn on and connet MTJs to PCSA. During this phase MTJ with lower resistnace (parallel state) dischare its coresponding output faster and the other output becomes V\textsubscript{DD}.

\begin{figure}[!t]
\centering
\includegraphics[width=\columnwidth]{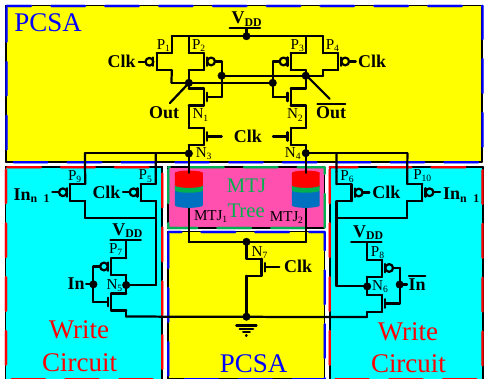}
\caption{Proposed spintronic adaptive approximate memory (SAAM) circuit}
\label{fig:adaptive-memory-circuit}
\end{figure}

\begin{figure}[!t]
\centering
\includegraphics[width=\columnwidth,trim=0 54bp 0 0,clip]{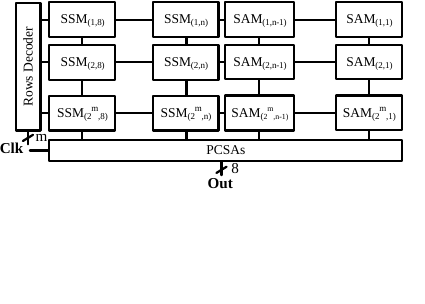}
\caption{Proposed \(2^m \times 8\) bits spintronic approximate memory array}
\label{fig:memory-array}
\end{figure}

\subsection{Approximation-Aware Training Method}\label{approximation-aware-training-method}

To prevent the loss of accuracy in applications such as neural networks, learning algorithms can be modified in such a way that the approximation in these algorithms is modeled. For this purpose, the following steps can be taken after each epochs:

\begin{enumerate}
\def\labelenumi{\arabic{enumi}.}
\item
  Extracting the weight matrix.
\item
  Adding errors to the least significant bits according to the structure and MTJ switching probability.
\item
  Using the new weight matrix in the next epoch.
\end{enumerate}

By performing the above steps, the effect of approximation is included in each epoch and as a result, higher accuracy can be achieved. It is also noteworthy that this method is independent of the type of learning algorithm used and can be used for different learning algorithms. Also, this method is only used in the learning phase, and as a result, it does not impose any hardware overhead.

\subsection{Adaptive Approximate Memory Cell}\label{adaptive-approximate-memory-cell}

Fig.~\ref{fig:adaptive-memory-circuit} shows the circuit schematic of the proposed spintronic approximate adaptive memory. In this circuit two transistors (P\textsubscript{9} and P\textsubscript{10}) are added to the circuit. These two transistors control the MTJ write current based on the input of the next significant bit (In\textsubscript{n+1}). When the next significant bit is zero, these two transistors turn on and higher current pass through the MTJs results in higher write probability.

Due to the need for control circuits, this method causes a slight increase in the hardware overhead of the proposed memory, but it has more applications compared to the approximation-aware training method describe in Section~\ref{approximation-aware-training-method} and is not only limited to the hardware implementation of neural networks. Also, this method can be used in combination with the approximate memory cell proposed in Section~\ref{approximate-memory-cell}, which is explained in following section.

\subsection{8-Bits Memory Array}\label{bits-memory-array}

Unlike low supply voltage SRAM and low refresh rate DRAM, in the proposed design we have bitwise control of the memory accuracy. Using this advantage, the memory array shown in Fig.~\ref{fig:memory-array} was proposed. In this memory array we used spintronic approximate memory (SAM) cell with reduced write circuit transistors size for least significant bits (LSB) and standard spintronic memory (SSM) cell for MSBs.

In the proposed 8-bits approximate memory array, \emph{n} can be any number between 0 and 8. Having more SAMs results in lower area and improved energy savings but at the expense of accuracy. Also, in the architecture shown in Fig.~\ref{fig:memory-array}, SAAM can be used instead of SAMs to increase accuracy. Another way to increase accuracy is to use SAM in LSBs, use SAAM in middle bits and use accurate memory cells in MSBs.

\section{Results and Discussions}\label{results-and-discusions}

In this section, we first evaluate the functional performance of the proposed SAM, followed by an assessment of its statistical performance. The statistical simulation takes into account fabrication process variations for realism. Finally, we explore the performance of the proposed memory in implementing various NNs and compare it with other approximate memories.

\subsection{Functional Simulations }\label{functional-simulations}

Using MTJ model proposed in \cite{ref13} and 40nm CMOS technology, the proposed circuit simulated using HSPICE tool. Table~\ref{tab:1} shows the parameters of the CMOS transistors and the MTJ devices and their variations. Table~\ref{tab:2} shows the performance of the proposed spintronic approximate memory cell compared to the conventional PCSA-based spintronic memory. In this table equivalent unit size transistor (UST) metric used for area comparison.

As Table~\ref{tab:2} shows the proposed spintronic approximate memory offers 30\% lower area and consumes 22\% and 32\% average and static power respectively. In term of write delay the proposed circuit is 4\% slower than conventional PCSA-based spintronic memory but as clock period is 5ns, the write delay of 4.9ns is still acceptable. Considering read delay, as the write transistor size reduction reduces the internal nodes capacitance, the proposed spintronic approximate memory offers 3\% lower read delay.

\begin{table}[!t]
\centering
\caption{Parameters of the CMOS Transistors and the MTJ Devices and Their Variations}
\label{tab:1}
\footnotesize\setlength{\tabcolsep}{3pt}
\resizebox{\columnwidth}{!}{%
\begin{tabular}{@{}
  >{\raggedright\arraybackslash}p{(\linewidth - 8\tabcolsep) * \real{0.156}}
  >{\raggedright\arraybackslash}p{(\linewidth - 8\tabcolsep) * \real{0.112}}
  >{\raggedright\arraybackslash}p{(\linewidth - 8\tabcolsep) * \real{0.377}}
  >{\raggedright\arraybackslash}p{(\linewidth - 8\tabcolsep) * \real{0.145}}
  >{\raggedright\arraybackslash}p{(\linewidth - 8\tabcolsep) * \real{0.210}}@{}}
\toprule
\multicolumn{3}{@{}>{\raggedright\arraybackslash}p{(\linewidth - 8\tabcolsep) * \real{0.665} + 4\tabcolsep}}{%
\begin{minipage}[b]{\linewidth}\raggedright
Parameter
\end{minipage}} & \begin{minipage}[b]{\linewidth}\raggedright
Value
\end{minipage} & \begin{minipage}[b]{\linewidth}\raggedright
\(\pm 3\sigma\) variation
\end{minipage} \\
\midrule
\multirow{8}{=}{\begin{minipage}[t]{\linewidth}\raggedright
MTJ
\end{minipage}} & \multicolumn{2}{>{\raggedright\arraybackslash}p{(\linewidth - 8\tabcolsep) * \real{0.509} + 2\tabcolsep}}{%
Shape} & \multicolumn{2}{>{\raggedright\arraybackslash}p{(\linewidth - 8\tabcolsep) * \real{0.335} + 2\tabcolsep}@{}}{%
Round} \\
& \multicolumn{2}{>{\raggedright\arraybackslash}p{(\linewidth - 8\tabcolsep) * \real{0.509} + 2\tabcolsep}}{%
MTJ diameter} & 40nm & 7.2\% \\
& \multicolumn{2}{>{\raggedright\arraybackslash}p{(\linewidth - 8\tabcolsep) * \real{0.509} + 2\tabcolsep}}{%
Barrier thickness} & 0.9nm & 5\% \\
& \multicolumn{2}{>{\raggedright\arraybackslash}p{(\linewidth - 8\tabcolsep) * \real{0.509} + 2\tabcolsep}}{%
Resistance area product} & 10\(\Omega\). \(\mu\)m\textsuperscript{2} & 15\% \\
& \multicolumn{2}{>{\raggedright\arraybackslash}p{(\linewidth - 8\tabcolsep) * \real{0.509} + 2\tabcolsep}}{%
Free layer thickness} & 0.9nm & 5\% \\
& \multicolumn{2}{>{\raggedright\arraybackslash}p{(\linewidth - 8\tabcolsep) * \real{0.509} + 2\tabcolsep}}{%
TMR under zero bias voltage (TMR\textsubscript{0})} & 200\% & 10\% \\
& \multicolumn{2}{>{\raggedright\arraybackslash}p{(\linewidth - 8\tabcolsep) * \real{0.509} + 2\tabcolsep}}{%
MTJ resistance} & 10\textasciitilde30k\(\Omega\) & -\/- \\
& \multicolumn{2}{>{\raggedright\arraybackslash}p{(\linewidth - 8\tabcolsep) * \real{0.509} + 2\tabcolsep}}{%
Switching time} & \textasciitilde5ns & -\/- \\
\multirow{4}{=}{\begin{minipage}[t]{\linewidth}\raggedright
Transis\-tors
\end{minipage}} & \multicolumn{2}{>{\raggedright\arraybackslash}p{(\linewidth - 8\tabcolsep) * \real{0.509} + 2\tabcolsep}}{%
Gate length} & 40nm & 5\% \\
& \multirow{3}{=}{Gate width} & Minimum size & 40nm & \multirow{3}{=}{10\%} \\
& & Conventional write circuit & 200nm \\
& & Approximate write circuit & 120nm \\
\multirow{4}{=}{\begin{minipage}[t]{\linewidth}\raggedright
Setup
\end{minipage}} & \multicolumn{2}{>{\raggedright\arraybackslash}p{(\linewidth - 8\tabcolsep) * \real{0.509} + 2\tabcolsep}}{%
Supply voltage} & 1.0V & 10\% \\
& \multicolumn{2}{>{\raggedright\arraybackslash}p{(\linewidth - 8\tabcolsep) * \real{0.509} + 2\tabcolsep}}{%
Temperature} & 300K & 270K to 360K \\
& \multicolumn{2}{>{\raggedright\arraybackslash}p{(\linewidth - 8\tabcolsep) * \real{0.509} + 2\tabcolsep}}{%
Simulation step} & 10ps & -\/- \\
& \multicolumn{2}{>{\raggedright\arraybackslash}p{(\linewidth - 8\tabcolsep) * \real{0.509} + 2\tabcolsep}}{%
Clock frequency} & 100MHz & -\/- \\
\bottomrule
\end{tabular}}
\end{table}

\begin{table}[!t]
\centering
\caption{Performance of the Proposed Approximate Memory}
\label{tab:2}
\footnotesize\setlength{\tabcolsep}{3pt}
\begin{tabular}{@{}
  >{\raggedright\arraybackslash}p{(\linewidth - 6\tabcolsep) * \real{0.1145}}
  >{\raggedright\arraybackslash}p{(\linewidth - 6\tabcolsep) * \real{0.2252}}
  >{\raggedright\arraybackslash}p{(\linewidth - 6\tabcolsep) * \real{0.3380}}
  >{\raggedright\arraybackslash}p{(\linewidth - 6\tabcolsep) * \real{0.3223}}@{}}
\toprule
\multicolumn{2}{@{}>{\raggedright\arraybackslash}p{(\linewidth - 6\tabcolsep) * \real{0.3397} + 2\tabcolsep}}{%
\begin{minipage}[b]{\linewidth}\raggedright
Implementation
\end{minipage}} & \begin{minipage}[b]{\linewidth}\raggedright
PCSA-based spintronic memory \cite{ref21}
\end{minipage} & \begin{minipage}[b]{\linewidth}\raggedright
Proposed spintronic approximate memory
\end{minipage} \\
\midrule
\multirow{3}{=}{Power} & Average (\(\mu\)W) & 24.5 & 19.1 \\
& Write (\(\mu\)W) & 19.8 & 15.9 \\
& Static (nW) & 987 & 674 \\
\multirow{2}{=}{Delay} & Read (ps) & 251 & 243 \\
& Write (ns) & 4.7 & 4.9\textsuperscript{a} \\
\multicolumn{2}{@{}>{\raggedright\arraybackslash}p{(\linewidth - 6\tabcolsep) * \real{0.3397} + 2\tabcolsep}}{%
UST} & 39 & 27 \\
\bottomrule
\end{tabular}

\textsuperscript{a} for successful write
\end{table}

\subsection{Statistical Analyses}\label{statistical-analyses}

For statistical analyses, first we simulate our design in the presence of the fabrication process variation using Monte-Carlo simulation. In the Monte-Carlo simulation the critical parameter of the circuit chosen using a Gaussian distribution with sigma value provided in Table~\ref{tab:1}.

\begin{table}[!t]
\centering
\caption{Statistical Analyses of the 8-Bits Proposed Approximate Spintronic Memory Array}
\label{tab:3}
\footnotesize\setlength{\tabcolsep}{3pt}
\begin{tabular}{@{}
  >{\raggedright\arraybackslash}p{(\linewidth - 12\tabcolsep) * \real{0.273}}
  >{\raggedright\arraybackslash}p{(\linewidth - 12\tabcolsep) * \real{0.116}}
  >{\raggedright\arraybackslash}p{(\linewidth - 12\tabcolsep) * \real{0.072}}
  >{\raggedright\arraybackslash}p{(\linewidth - 12\tabcolsep) * \real{0.107}}
  >{\raggedright\arraybackslash}p{(\linewidth - 12\tabcolsep) * \real{0.144}}
  >{\raggedright\arraybackslash}p{(\linewidth - 12\tabcolsep) * \real{0.149}}
  >{\raggedright\arraybackslash}p{(\linewidth - 12\tabcolsep) * \real{0.139}}@{}}
\toprule
\multicolumn{2}{@{}>{\raggedright\arraybackslash}p{(\linewidth - 12\tabcolsep) * \real{0.389} + 2\tabcolsep}}{%
\begin{minipage}[b]{\linewidth}\raggedright
Implementation
\end{minipage}} & \begin{minipage}[b]{\linewidth}\raggedright
ER
\end{minipage} & \begin{minipage}[b]{\linewidth}\raggedright
MED
\end{minipage} & \begin{minipage}[b]{\linewidth}\raggedright
NMED
\end{minipage} & \begin{minipage}[b]{\linewidth}\raggedright
MRED
\end{minipage} & \begin{minipage}[b]{\linewidth}\raggedright
NoEB
\end{minipage} \\
\midrule
\multicolumn{2}{@{}>{\raggedright\arraybackslash}p{(\linewidth - 12\tabcolsep) * \real{0.389} + 2\tabcolsep}}{%
Low V\textsubscript{dd} SRAM \cite{ref8}} & 95 & 255 & 7.5 & 52 & 2.9 \\
\multicolumn{2}{@{}>{\raggedright\arraybackslash}p{(\linewidth - 12\tabcolsep) * \real{0.389} + 2\tabcolsep}}{%
Low \emph{f} DRAM \cite{ref9}} & 91 & 255 & 6.3 & 48 & 3.4 \\
\multicolumn{2}{@{}>{\raggedright\arraybackslash}p{(\linewidth - 12\tabcolsep) * \real{0.389} + 2\tabcolsep}}{%
Proposed in \cite{ref18}} & 98 & 255 & 6.7 & 67 & 2.6 \\
\multicolumn{2}{@{}>{\raggedright\arraybackslash}p{(\linewidth - 12\tabcolsep) * \real{0.389} + 2\tabcolsep}}{%
Proposed in \cite{ref19}} & 92 & 255 & 4.6 & 51 & 2.9 \\
\multirow{5}{=}{Proposed spintronic approximate memory} & 1-bit & 73 & 1 & 0.74 & 4.0 & 7.1 \\
& 2-bits & 84 & 3 & 0.81 & 5.9 & 6.2 \\
& 3-bits & 91 & 7 & 0.98 & 7.1 & 5.2 \\
& 4-bits & 94 & 15 & 1.01 & 10.1 & 4.5 \\
& 5-bits & 97 & 31 & 2.91 & 21.5 & 3.8 \\
\multirow{5}{=}{Proposed spintronic adaptive approximate memory} & 1-bit & 68 & 1 & 0.64 & 3.1 & 7.9 \\
& 2-bits & 81 & 3 & 0.76 & 5.2 & 7.1 \\
& 3-bits & 90 & 7 & 0.91 & 6.7 & 6.9 \\
& 4-bits & 92 & 15 & 0.98 & 9.1 & 6.7 \\
& 5-bits & 94 & 31 & 1.41 & 14.3 & 6.1 \\
\bottomrule
\end{tabular}
\end{table}

Table~\ref{tab:3} shows the results of the statistical analyses including error rate (ER), maximum error distance (MED), normalized mean error distance (NMED), mean relative error distance (MRED), and the number of effective bits (NoEB) \cite{ref22}. The NoEB metric provides an indication of the number of bits in the output that are free from errors \cite{ref23}. It serves as a measure of the accuracy and reliability of the output in terms of bit correctness.

Table~\ref{tab:3} indicates that low supply voltage SRAM and low refresh rate DRAM exhibit high MED, NMED, and MRED values. This is primarily due to their lack of bitwise control, which also resulting in low NoEB. In contrast, the proposed design, thanks to its bitwise control, offers significantly improved accuracy metrics. It\textquotesingle s important to note that the results in Table~\ref{tab:3} are based on Monte-Carlo simulations, which simulate real-world scenarios. Also, as Table~\ref{tab:3} indicates using SAAM significantly improves accuracy metric which confirms the motivation behind its design.

\subsection{Neural Network Implementation}\label{neural-network-implementation}

To comprehensively assess the performance of the proposed design in neural network implementation, we utilized it to store the weights of two distinct networks: LeNet-5 \cite{ref24} and a multilayer perceptron (MLP). These networks were trained using MNIST and FMNIST datasets. Furthermore, to ensure a fair and informative comparison, we implemented all networks using both signed and unsigned weight representations.

\begin{figure}[!t]
\centering
\includegraphics[width=\columnwidth]{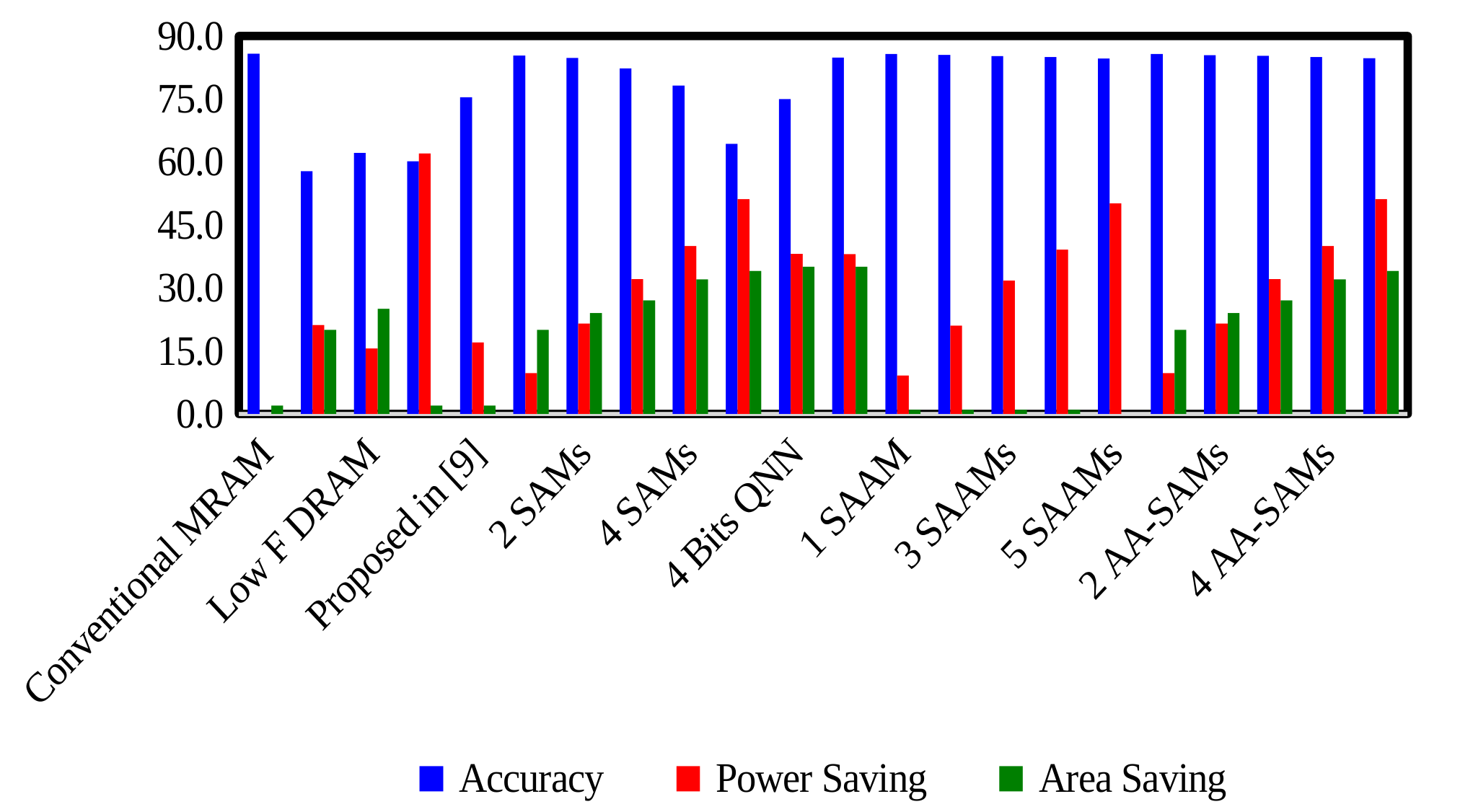}
\caption{Accuracy vs power saving vs area saving for MLP using unsigned weight}
\label{fig:mlp-unsigned}
\end{figure}

\begin{figure}[!t]
\centering
\includegraphics[width=\columnwidth]{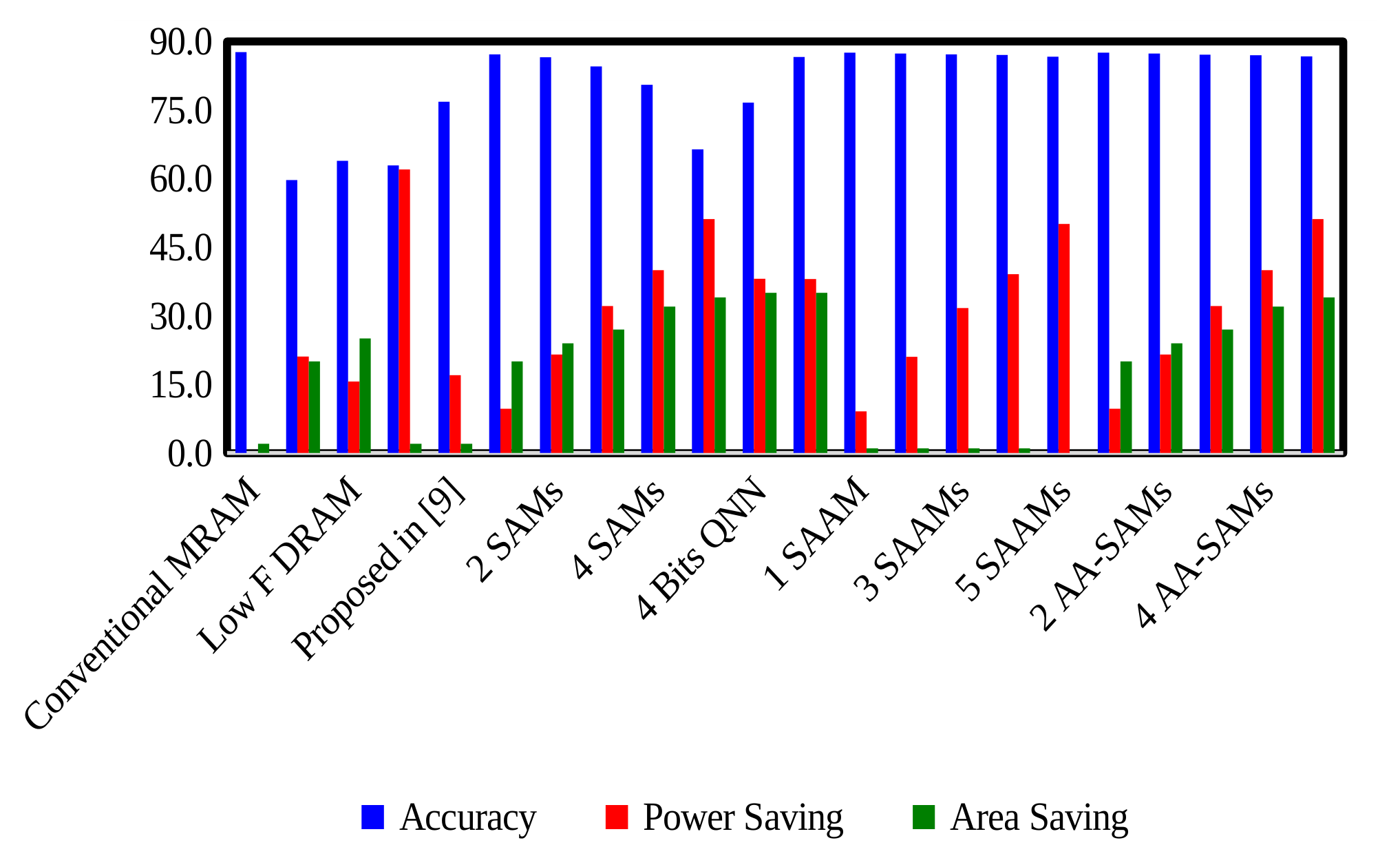}
\caption{Accuracy vs power saving vs area saving for LeNet-5 using unsigned weight}
\label{fig:lenet-unsigned}
\end{figure}

It is noteworthy that except for 4 bits QNN, all the implementations were done in the same conditions and only the memory used to store the weights was different. Figs.~\ref{fig:mlp-unsigned} and~\ref{fig:lenet-unsigned} compare accuracy, power savings, and area savings for the MLP and LeNet-5 with unsigned weights.

As depicted in Figs.~\ref{fig:mlp-unsigned} and~\ref{fig:lenet-unsigned}, employing 2 SAMs yields accuracy nearly equivalent to that of an accurate implementation. For energy-constrained applications, 3 or even 4 approximate bits can be employed. With 3 or 4 approximate bits, up to 40\% power efficiency is achievable at the expense of only 5\% to 10\% drop in accuracy. It\textquotesingle s worth noting that the power efficiency of 4 approximate bits matches that of a 4 bits QNN while still maintaining higher accuracy than a 4 bits QNN.

Also, as Figs.~\ref{fig:mlp-unsigned} and~\ref{fig:lenet-unsigned} show using even 5 SAAMs or SAM with approximation-aware learning offer the same accuracy as accurate memory, which highlighted the advantage of these two designs. According to these facts, SAM can be used with the approximation-aware learning method for applications that only aim the hardware implementation of neural networks. For more general applications, SAAM can also be used, which, in addition to acceptable accuracy, consumes up to 50\% less power.

Compared to low supply voltage SRAM and low refresh rate DRAM the implementation based on the proposed memory by far surpasses them both in power saving and accuracy. The reason for this because of lack of bitwise accuracy control in those methods as explained in Section~\ref{cmos-approximate-memory-implementation}.

\section{Conclusion}\label{conclusion}

This paper proposed SAAM, which represents a significant advancement in approximate memory technology, offering a balance between power efficiency, area savings, and accuracy. Its innovative use of spintronics technologies and adaptive approximation techniques enables more efficient neural network implementations, particularly on power-constrained devices. Statistical simulations confirm SAAM\textquotesingle s superiority over conventional methods in terms of error rates and effectiveness. The application of SAAM in neural networks, investigated by implementing LeNet-5 and MLP, shows promising results with minimal accuracy loss, highlighting its potential usage in AI and edge computing applications. The neural network implementation result based on the proposed SAM and SAAM and also approximation-aware learning algorithm, demonstrates a up to 40\% reduction in power consumption and 25\% lower area overhead compared to traditional methods. Additionally, the adaptability in SAAM ensures a negligible accuracy loss of less than 3\%.

\bibliographystyle{IEEEtran}
\bibliography{references}

\end{document}